\documentclass[english,10pt]{article}

\usepackage[utf8]{inputenc}
\usepackage[T1]{fontenc}
\usepackage[english]{babel}
\usepackage{graphicx} 
\usepackage{latexsym}
\usepackage{amscd}
\usepackage{amsmath}
\usepackage{amssymb}
\usepackage{verbatim}
\usepackage{color}
\usepackage{indentfirst}
\usepackage{bm}
\usepackage{dirtytalk}
\usepackage{empheq}

\begin{document}
\begin{center}
	
    {\large \textbf{Acceleration of nonrelativistic charged particles by weak quasi-magnetostatic kinetic turbulence in unmagnetized plasma
    }}
    \\
	\medskip
	{ \textbf{N.\:A.~Emelyanov$^{1,2}$}}\\
	\medskip
	\textit{$^{1}$A.V. Gaponov-Grekhov Institute of Applied Physics of the Russian Academy of Sciences,\\ Ulyanov str. 46, Nizhny Novgorod, 603950 Russia\\}
	\textit{$^{2}$Pulkovo Astronomical Observatory of the Russian Academy of Sciences,\\ Pulkovo chaussee 65, Saint Petersburg, 196140 Russia\\ }

	\textit{n.emelyanov@ipfran.ru}
	
\end{center}
\begin{abstract}
\label{abstract}
\par Stochastic charged particles acceleration by kinetic weakly propagating (or non-propagating) electromagnetic turbulence in a homogeneous nonrelativistic unmagnetized plasma is considered in a framework of quasi - linear Fokker - Planck equation with generalized velocity diffusion tensor components. For the model type of turbulent fluctuations spectral distribution the analytical properties of the velocity longitudinal diffusion coefficient are investigated. Increased efficiency of particles stochastic acceleration by small-scale, i.e. $k\delta\gg1$ (where $\delta$ is a plasma skin length), in contrast to large-scale, $k\delta\ll1$, spectral component of a weak kinetic quasi - magnetostatic turbulence is revealed. The analytical expressions for the quasi-stationary velocity distribution function and the flux of accelerated charged particles in a weakly turbulent plasma are found. 
\end{abstract}
\section{Introduction}
\label{sec1}
\par Acceleration of charged particles is one of the most common phenomena in collisionless cosmic and laboratory plasmas, which frequently appears as a manifestations of nonequilibrium turbulent processes in it. Fluxes of accelerated particles were detected since the first laboratory experiments with turbulent plasmas \cite{cytovicIntroductionTheoryPlasma1972} and considered to appear in a vast range of cosmic conditions, from solar corona \cite{toptyginCosmicRaysInterplanetary1985,millerCriticalIssuesUnderstanding1997,aschwandenParticleAccelerationKinematics2002,zharkovaRecentAdvancesUnderstanding2011,gritsykModernAnalyticModels2023a} to galactic interstellar medium \cite{ginzburgOriginCosmicRays1964,schlickeiserCosmicRayAstrophysics2002,shalchiNonlinearCosmicRay2009,zweibelMicrophysicsMacrophysicsCosmic2013}. The significant interest to this research area is motivated largely by the existing fundamental problem of charged particles interaction with turbulent electric and magnetic fields, leading to the appearance of anomalous plasma transport, electrical and thermal properties, which is important for a number of practical applications, such that are in the thermonuclear fusion technologies \cite{hortonjrTurbulentTransportMagnetized2014}. In addition to that accelerated charged particles can serve as a rich source of information about the processes in remote astrophysical plasma conditions, such as high - energy cosmic rays, which are ubiquitous in space environment and, for example, contribute to the essential part of galactic energy content and play a pivotal role in the formation of different plasma structures \cite{ginzburgOriginCosmicRays1964,bellTurbulentAmplificationMagnetic2004,bellInteractionCosmicRays2005,strongCosmicRayPropagationInteractions2007,koteraAstrophysicsUltrahighEnergyCosmic2011}.
\par Unlike some other acceleration mechanisms, which are quite effective, but imply realization of special magnetic field configurations, such as acceleration by direct electric field \cite{millerCriticalIssuesUnderstanding1997,aschwandenParticleAccelerationKinematics2002,tsiklauriMechanismParallelElectric2006,zaitsevParticleAccelerationPlasma2015a}, which appears, for example, during a magnetic reconnection process, or acceleration by betatron mechanisms \cite{brownBetatronAccelerationLarge1975}, playing an important role in collapsing magnetic traps, the turbulent acceleration does not require special conditions (except for the achievement of some instability threshold) and seems to be quite robust and universal mechanism of acceleration in both, laboratory and cosmic plasmas.
\par The main focus of the previous research in laboratory plasma physics was mainly directed to the interaction of charged particles with the turbulent electric field fluctuations, which commonly appear due to ion-acoustic, Langmuir or low-hybrid drift instabilities \cite{davidsonMethodsNonlinearPlasma1972,cytovicIntroductionTheoryPlasma1972,hortonjrTurbulentTransportMagnetized2014}. However, significant amount of literature in the cosmic plasma research (first of all in the cosmic ray transport problem), since the original E. Fermi paper \cite{fermiOriginCosmicRadiation1949}, is devoted to the acceleration of particles by magnetohydrodynamic (MHD) turbulence and their interaction with omnipresent in space environment \say{magnetic clouds}. Electromagnetic kinetic turbulence is also widely discussed as an important component for the acceleration mechanism (see, e.g., \cite{aschwandenParticleAccelerationKinematics2002,millerCriticalIssuesUnderstanding1997,zharkovaRecentAdvancesUnderstanding2011}). 
\par However, generation of strong cosmic magnetic field, especially MHD turbulent field, frequently is quite a problematic task. In this respect a notable fraction of works is related to the generation of weakly-propagating or purely aperiodic waves \cite{schlickeiserQuasilinearTheoryGeneral2014,yoonKineticInstabilitiesSolar2017,yoonSolarWindTemperature2019} by different types of kinetic plasma instabilities, such as oblique electron firehose (oblique EFI \cite{camporealeElectronFirehoseInstability2008,lazarAperiodicFirehoseInstability2023}) or ordinary mode ones (OMI, often also referred a Weibel instability \cite{weibelSpontaneouslyGrowingTransverse1959,yoonSpontaneousThermalMagnetic2007a,ibscherExistenceWeibelInstability2012,vaginGrowthRateAperiodic2014,emelyanovWeibelInstabilityPresence2024}). Such kind of quasi-magnetostatic turbulence preferably develops in high $\beta$ regions with anisotropic velocity distribution functions (VDF) and widely observed in numerical and laboratory experiments \cite{marschKineticPhysicsSolar2006,leDriftTurbulenceParticle2018,cozzaniDirectObservationsElectron2023}, for example, in simulations of electric current sheets and magnetic reconnection processes by particle-in-cell methods \cite{leThreedimensionalStabilityCurrent2019,grahamRoleKineticInstabilities2025,berriotTearingdrivenReconnectionEnergy2026}. Also aperiodic instabilities are commonly involved for the description of relativistic collisionless shock waves formation \cite{medvedevGenerationMagneticFields1999,bellTurbulentAmplificationMagnetic2004}, solar (and stellar) wind turbulence \cite{marschKineticPhysicsSolar2006,yoonSolarWindTemperature2019} and generation of primordial cosmological magnetic filed (see e.g. \cite{schlickeiserQuasilinearTheoryGeneral2014}). 
\par However, the direct acceleration of charged particles by kinetic quasi - magnetostatic turbulence unlike the case of propagating electromagnetic waves is poorly investigated and needed a special consideration. Recently, in a number of works (see \cite{schlickeiserQuasilinearTheoryGeneral2014,schlickeiserCosmicRayTransport2015}) the quasi-linear kinetic approach was applied in this task to obtain generalized velocity diffusion coefficients in the Fokker-Planck equation \cite{landauCourseTheoreticalPhysics101981} and analytical expressions for the effective drag force, which can be used for the description of particles interaction with aperiodic electromagnetic perturbations in unmagnetized cosmic plasma. 
\par The current paper presents a development of the generalized quasi-linear approach for the problem of particles acceleration by quasi-magnetostatic (or weakly/non-propagating electromagnetic) fluctuations generated through the aperiodic kinetic instabilities, such as Weibel - type ones or oblique EFI, mentioned above, in unmagnetized nonrelativistic homogeneous plasma. 
\par This article consist on several sections. In the Sec.~\ref{sec2} a brief derivation of the generalized Fokker - Planck coefficients and discussion of basic assumptions of the considered acceleration mechanism are given. Section \ref{sec3} is devoted to the description of adopted model approximate expressions for the quasi - magnetostatic turbulent field spectral distribution functions and investigation of analytical properties of the longitudinal velocity diffusion coefficient. In the Sec.~\ref{sec4} the explicit formulas for the quasi-stationary VDF and the flux of accelerated particles in turbulent plasma are obtained. The last section contains conclusions and a discussion of some open questions.     
 
\section{General velocity diffusion tensor components}
\label{sec2}
\par Although particles acceleration by different types of plasma kinetic turbulence is a highly developed topic, which has been largely investigated in a grate number of articles and monographs (see, e.g., \cite{cytovicIntroductionTheoryPlasma1972,aschwandenParticleAccelerationKinematics2002,zharkovaRecentAdvancesUnderstanding2011,zweibelMicrophysicsMacrophysicsCosmic2013}), the interest to the formation of weakly or nonpropagating electromagnetic turbulence (such as Weibel - type) in a homogeneous unmagnetized cosmic plasmas and associated processes, such as the emergence of anomalous charged particles transport, appeared not so far  \cite{feltenSpontaneousElectromagneticFluctuations2013,yoonThermalFluctuationLevels2014,schlickeiserQuasilinearTheoryGeneral2014}. However the  acceleration mechanism related to kinetic quasi - magnetostatic fluctuations, to the best of the authors knowledge, was not thoroughly investigated. Though the basic physical principles of such kind of acceleration are not totally new and to a large extend reproduce the original E. Fermi's second order processes, it has some specific features, which have to be taken into account. In particular, for the kinetic approach based on quasi - linear system of Vlasov - Maxwell equations \cite{cytovicIntroductionTheoryPlasma1972}, when the condition of weakly unstable or damping waves, i.e. $\omega\ll\gamma$, where $\omega$ and $\gamma$ are the real and imaginary parts of turbulent wave frequency, is not valid, the generalized particle velocity diffusion coefficient, free from this restriction, have to be used \cite{schlickeiserQuasilinearTheoryGeneral2014}.  
\par Though the general scheme for the derivation of kinetic quasi - linear equations is well - known, below we briefly go through the basic steps of it. Let us consider an ensemble of plasma charged particles characterized by velocity distribution function $F$, which is the solution of kinetic equation
\begin{align}\label{eq:Basic_Kinetic_Eq1}
    \frac{\partial F}{\partial t}+\mathbf{v}\cdot \frac{\partial F}{\partial \mathbf{r}} +\frac{q}{m} \left[\mathbf{E}+\frac{1}{c}(\mathbf{v}\times\mathbf{B}) \right] \cdot\frac{\partial F}{\partial \mathbf{v}}=0.
\end{align}
Here, the quantities $\mathbf{E}$ and $\mathbf{B}$ are electric and magnetic field components of turbulent fluctuations. Below we assume that average values of this quantities are absent, i.e. $\left\langle \mathbf{E}\right\rangle, \langle\mathbf{B}\rangle = 0$. Besides that, we also restrict our consideration only by the case of weak turbulence, so that inequalities $\langle E^2\rangle/8\pi,\langle B^2\rangle/8\pi \ll P$ are satisfied, where $P$ denotes plasma gas pressure. 
\par The kinetic Eq.~(\ref{eq:Basic_Kinetic_Eq1}) should be complemented by the corresponding equation for the electric and magnetic fields. As the  fluctuations are assumed to be purely transverse (no electrostatic part), for the following consideration it is convenient to use the well-known relations of vector potential $\mathbf{A}$ with the electromagnetic field components:
\begin{align}\label{eq:Field_expressinos}
     \mathbf{E}=-\frac{1}{c}\frac{\partial \mathbf{A}}{\partial t},\ \ \ 
     \mathbf{B}=\nabla\times \mathbf{A}.
\end{align}
The corresponding equation for the turbulent waves can be explicitly written:
\begin{align}\label{eq:A_wave_equation}
    \nabla^2\mathbf{A}-\frac{1}{c^2}\frac{\partial}{\partial t}\hat{\mathbf{\varepsilon}}_{t}\frac{\partial\mathbf{A}}{\partial t}=-\frac{4\pi}{c}\mathbf{j}^{(0)},
\end{align}
where $\mathbf{j}^{(0)}$ is the turbulent electric current density, appeared through some kinetic aperiodic (or quasi-aperiodic) instability of the initially nonequilibrium VDF of the considered ensemble of particles or another plasma part, and $\hat{\mathbf{\varepsilon}}_{t}$ is an integral operator of the transverse dielectric permittivity.
Also, for the sake of subsequent notation simplification the following symbolic form for the liner differential operator is used:
\begin{align}\label{eq:D_operator}
     \hat{D}[\mathbf{A}]=-\frac{q}{mc}\Big\{\frac{\partial \mathbf{A}}{\partial t}-\mathbf{v}\times(\nabla\times\mathbf{A}) \Big\}.
\end{align}
\par In the case of weak turbulence the solution of the Eq.~(\ref{eq:Basic_Kinetic_Eq1}) can be found as a perturbation series $F = f_{0} + f_{1} + ...$, where the $f_{i}$ term is proportional to the turbulent fluctuation amplitude with the corresponding power index. 
Substituting VDF in the above specified form into the Eq.(\ref{eq:Basic_Kinetic_Eq1}) and providing ensemble averaging over the turbulent fluctuations one can obtain the standard system of quasi-linear kinetic equations \cite{cytovicIntroductionTheoryPlasma1972}:
\begin{subequations}\label{eq:quasi-linear_system}
	\begin{empheq}[left = \empheqlbrace]{align}
	\label{eq:ql_syst_average}
		\frac{\partial f_{0}}{\partial t} + \mathbf{v}\cdot \frac{\partial f_{0}}{\partial \mathbf{r}} + \left\langle\mathbf{\hat{D}}[\mathbf{A}]\cdot \frac{\partial f_{1}}{\partial \mathbf{v}}\right\rangle = 0,\\[4pt]
	\label{eq:ql_syst_fluct}
		\frac{\partial f_{1}}{\partial t} + \mathbf{v}\cdot \frac{\partial f_{1}}{\partial \mathbf{r}} + \mathbf{\hat{D}}[\mathbf{A}] \cdot\frac{\partial f_{0}}{\partial \mathbf{v}} = 0.
	\end{empheq}
\end{subequations}
Here, we limited ourselves only by the first order of the perturbation series, omitting all the terms of higher orders.
\par Solving the Eq.~(\ref{eq:ql_syst_fluct}) of this system for the fluctuating part of the VDF $f_{1}$ and substituting it into the Eq.~(\ref{eq:ql_syst_average}), the standard equation of the Fokker - Planck type for the averaged particles distribution function $f_{0}$ can be obtained:
\begin{align}\label{eq:fokker-planck}
	\frac{\partial f}{\partial t} + \mathbf{v}\cdot \frac{\partial f}{\partial \mathbf{r}} =  \frac{\partial}{\partial v_{\alpha}} \mu_{\alpha\beta}\frac{\partial f}{\partial v_{\beta}} \equiv \mathcal{C}\left\{f \right\}.
\end{align} 
The notation $\mathcal{C}\left\{f \right\}$ is introduced for the collision operator, and the lower index \say{0} for the averaged VDF is omitted here and everywhere below.
\par The explicit form of the velocity diffusion tensor components $\mu_{\alpha\beta}$ depends on the correlation matrix of electric current fluctuations $\bar{j}^{2}_{ij}$, which appears in the Eq.~(\ref{eq:ql_syst_average}) after the substitution in it solutions of Eqs.~(\ref{eq:A_wave_equation}) and (\ref{eq:ql_syst_fluct}), and the turbulent field ensemble averaging \cite{schlickeiserQuasilinearTheoryGeneral2014}.
\par The analytical properties of the generalized Fokker-Planck coefficients with the correlation matrix of turbulent electric currents $\bar{j}^{2}_{ij}$ hardly can be investigated in a general form. Therefore, some model simplifying assumption about the turbulent fields qualities are needed. In the case of isotropic and divergence free fluctuations this correlation matrix takes the form:
\begin{align}\label{eq:Isotrop_turb}
    \bar{j}_{ij}^2(\omega,\mathbf{k})=\frac{1}{2}\bar{j}^2(\omega,k)\left(\delta_{ij}-\frac{k_{i}k_{j}}{k^2}\right),
\end{align}
where the symbol $\delta_{ij}$ denotes the Kronecker operator, $\omega$  and $\mathbf{k}$ are frequency and wave vector of turbulent fluctuations respectively. 
In that case the velocity diffusion tensor can be written in a simple form: 
 \begin{align}\label{eq:diffus_tensor_struct}
    \hat{\mu}_{\alpha\beta}=\mu_{\perp}\delta_{\alpha\beta}+(\mu_{\|}-\mu_{\perp})\frac{v_{\alpha}v_{\beta}}{v^2}.
\end{align}
\par As it clear from this expression, the introduced longitudinal and transverse components of Fokker - Planck coefficients tensor, $\mu_{\|}$ and $\mu_{\perp}$, respectively, describe plasma particle energy and angular diffusion. The explicit formulas for this quantities can be written as follows:
\begin{subequations}
	\begin{align}
	\label{eq:Long_diffus_coeff}
		\mu_{\|}(v)=\left(\frac{4\pi q}{mc} \right)^2\frac{v^2}{c^2}\int_{0}^{+\infty} \int_{0}^{kv}\frac{\omega^2}{k^2v^2}\left(1-\frac{\omega^2}{k^2v^2}\right) \frac{\bar{j}^2(\omega,k)}{|\Lambda_{k}(\omega,k)|^2}\frac{d\omega dk}{kv(2\pi)^2}, \\[5pt]
	\label{eq:Perp_diffus_coeff}
		\mu_{\perp}(v)=\frac{1}{2}\left(\frac{4\pi q}{mc} \right)^2\frac{v^2}{c^2}\int_{0}^{+\infty}\int_{0}^{kv} \left(1-\frac{\omega^2}{k^2v^2}\right)^{2}\frac{\bar{j}^2(\omega,k)}{|\Lambda_{k}(\omega,k)|^2}\frac{ d\omega dk }{kv(2\pi)^2}.
	\end{align}
\end{subequations}
Here, the $\Lambda_{k}$ factor in the denominators of above relations is the dispersion function, introduced through the expression
\begin{align}\label{eq:Lambda_tensor}
    {\Lambda_{k}}(\omega,\mathbf{k}) = 1 - \frac{\omega^2}{k^2c^2}\varepsilon_{t}(\omega,\mathbf{k}),
\end{align}
which is related to the transverse dielectric permittivity:
\begin{align}\label{eq:transverse_dielectric_permittivity_v2}
    \varepsilon_{t}(\omega,\mathbf{k})=1+\frac{2\pi q^2}{m\omega k^2}\int\frac{\left(\mathbf{k}\times\mathbf{v}\right)^2}{\omega-\mathbf{k}\cdot\mathbf{v}+i\gamma}\frac{1}{v}\frac{\partial f}{\partial{v}}d^{3}v.
\end{align}
The latter equation is valid for the angular independent VDF, i.e. $f \equiv f(v)$, but since everywhere below we take into account only the case of particles acceleration by isotropic turbulence, this is not a significant restriction. 
\par If the spectral distribution of electric current density $\bar{j}^{2}$ in the Eq.~(\ref{eq:Long_diffus_coeff}) is given, the longitudinal component of the velocity diffusion tensor could be computed explicitly, and along with the Eqs.~(\ref{eq:Lambda_tensor}), (\ref{eq:transverse_dielectric_permittivity_v2}) it determines the rate of particles energy diffusion and stochastic acceleration, and, thus, the flux of accelerated particle. Although, the function $\bar{j}^{2}$ is generally unknown, it can be specified by some experimental data or additional model assumptions.   
\section{Kinetic quasi - magnetostatic turbulence}
\label{sec3}
\subsection{Acceleration efficiency function}
\label{subsec_gen_express}
\par In this section the particle acceleration process is considered in the framework of quasi-linear kinetic equations with the discussed above generalized Fokker - Planck diffusion coefficients in the case of some model spectral distribution functions of turbulent nonpropagating, i.e. $\omega_{r}\equiv0$ (or weakly propagating, $\omega_{r}\ll\gamma$), electromagnetic fluctuations. 
\par If the VDF of plasma particles under consideration is initially isotropic or the timescales of interest are much larger than the characteristic time of the VDF isotropisation the stochastic acceleration processes can be treated independently, as there is no contribution from the angular diffusion part of the collision operator. Thus in the quasi-linear approximation the interaction of charged plasma particles with turbulent fluctuations can be described by the term
\begin{align}\label{eq:fp_trurb_coll_term}
   \frac{\partial f}{\partial t} \Big\lvert_{Turb} := \frac{1}{v^2}\frac{\partial}{\partial v}v^2\mu_{\|}(v)\frac{\partial f}{\partial v}.
\end{align}
\par This expression along with the Eq.~(\ref{eq:Long_diffus_coeff}) describe energy diffusion of particles in turbulent plasma, and the equality of this term to zero gives the stationary (or quasi-stationary) VDF and flux of accelerated particles. However this task can not be solved in a general way without additional assumptions, as the explicit formula for the longitudinal velocity diffusion coefficient contains the unknown spectral distribution of turbulent electric current densities $\bar{j}^2$, which have to be determined separately. 
\par Taking into account that aperiodic (or quasi-aperiodic) electromagnetic turbulent fluctuations \cite{schlickeiserQuasilinearTheoryGeneral2014}, such as Weibel - type \cite{weibelSpontaneouslyGrowingTransverse1959,yoonSpontaneousThermalMagnetic2007a,camporealeElectronFirehoseInstability2008,lazarAperiodicFirehoseInstability2023}, can be considered as quasi-magnetostatic, there is no particular dispersion relation, i.e. their real parts of frequencies and wave vectors have to be treated as independent quantities. For the sake of simplicity we use a common assumption about the factorization of electric currents fluctuation spectral distribution function, so that: 
\begin{align}\label{eq:el_cur_SpDistr}
   \bar{j}^2(\omega,k)=2\pi W(k)\text{S}_{k}(\omega),
\end{align}
where $W(k)$ is the wave number spectral distribution, and $S_{k}(\omega)$ can be attributed to the, so-called, dynamical correlation function.
\par After substituting the spectral distribution of electric current fluctuations $\bar{j}^2$ in the specified form into the expression for the longitudinal velocity diffusion coefficient, the latter can be rewritten as follows:
 \begin{align}\label{eq:long_Diml_Cdiff}
    \mu_{\|}=\left(\frac{4\pi q}{mc} \right)^2\int_{0}^{+\infty} W(k)G_{k}\frac{dk}{2\pi kc}.
\end{align}
The introduced in this expression quantity $G_{k}$ is a function of particles energy and depends on the exact form and analytical properties of the dynamical correlation function $S_{k}$. Explicitly, by the comparison with the Eq.~(\ref{eq:Long_diffus_coeff}) it is clear that this quantity should be defined by the further integral relation:  
\begin{align}\label{eq:Gk_ac_ef_gen}
	G_{k} := \frac{v}{c}\int_{0}^{kv}\left( \frac{\omega}{kv}\right)^2\frac{ 1 - \left( {\omega}/{kv}\right)^2}{\left| \Lambda_{k}\left({\omega}/{kc} \right) \right|^{2}}S_{k}(\omega) d\omega.
\end{align}
From the form of Eq.~(\ref{eq:long_Diml_Cdiff}) and the above given definition it follows, that the function $G_{k}$ has the meaning of amplitude of the plasma particle energy diffusion coefficient for a fixed turbulence wave number $k$, and ,therefore, describes the effectiveness of acceleration process by particular turbulent spectral component (thus, below it is called the acceleration efficiency function). The introduction of such kind of function is convenient for the further analysis as it depends only on particles energy and particular model of dynamical properties of quasi-magnetostatic turbulence and directly characterizes stochastic acceleration process. The absolute value of the longitudinal diffusion coefficient $\mu_{\|}$, which determines turbulent fields - particles interaction for the whole fluctuations spectrum can be obtained by the simple integration of the $G_{k}$ function with the given spectral distribution $W_{k}$.  
\par To provide further analysis, dynamical correlation function $S_{k}$ should be specified. We adopted an approximate analytical formula of the gaussian - type distribution, which is a simple regularization of the delta - function $\delta(\omega)$, corresponding to purely magnetostatic turbulence, when there is no acceleration and plasma particles conserve their energy in turbulent encounters. It also can be noted that similar kind of correlation function is widely used in a theory of hydrodynamic and MHD turbulence (some times referred as "random sweeping" model \cite{shalchiPerpendicularTransportEnergetic2020}), and reflects the situation when the small - scale fluctuations \say{frozen} in the medium, which undergoes large - scale random motions. Thus the explicit form of the dynamic correlation function can be written as follows:
\begin{align}\label{eq:sweep_model}
   \text{S}_{k}(\omega) = \frac{\tau_{coh}(k)}{\sqrt{\pi}}\exp\left[ -\omega^2\tau_{coh}^{2}(k)\right] .
\end{align}
The introduced in this formula parameter $\tau_{coh}(k)$ denotes the characteristic time of coherency for the quasi-magnetostatic fluctuations. It is also convenient to define the dimensionless parameter of turbulent field coherency $\xi_{k}:=kc\tau_{coh}(k)$, which describes the ratio of characteristic turbulent coherency length $c\tau_{coh}$ and fluctuation wave length.
\par Substituting the dynamical correlation function in the form (\ref{eq:sweep_model}) into the Eq.~(\ref{eq:Gk_ac_ef_gen}) and introducing the dimensionless integration variable $ x:=\omega/kv$,
after some obvious transformations the efficiency acceleration function $G_{k}$ can be rewritten in the following form:
\begin{align}  \label{eq:Gk_dimle_ac_func}
   G_{k}^{(\infty)}(\xi,\beta)=\frac{\xi_{k}\beta^2}{\sqrt{\pi}}\int_{0}^{1} \frac{x^2\left(1-x^2\right)}{|\Lambda_{k}(\beta x)|^2}\exp({-\xi^2_{k}\beta^2x^2})dx.
\end{align}
Here, the parameter $\beta=v/c$ denotes dimensionless velocity of particles and the upper index $(\infty)$ is used to indicate the gaussian model (\ref{eq:sweep_model}) for the dynamical correlation function. Under assumptions made above the quantity defined by the expression (\ref{eq:Gk_dimle_ac_func}) for a given VDF is a function of only two variables: the absolute value of plasma particles velocity $\beta$ and the turbulence time coherency parameter $\xi_{k}$, though this result is based on a specified model form of turbulent fluctuation distribution and some other assumptions, in particular, that the quasi - magnetostatic turbulent field is not affected by the turbulence - particles interactions, which transfer fluctuations energy to particles, and considered to be fixed. This is actually not the consistent approach, and the kinetic equation necessarily should be added by the equation for turbulent field spectral intensity. However, for sufficiently short time scales, or at the presence of constant turbulent perturbations energy source this backward influence can be neglected. 
\par The analysis of analytical properties of the $G_{k}^{(\infty)}$ function requires the choose of the plasma transverse dielectric permittivity $\varepsilon_{t}$ explicit form. However, in its own turn, this requires the finding of self - consistent solution of the system of Eqs.~(\ref{eq:fokker-planck}), (\ref{eq:transverse_dielectric_permittivity_v2}), (\ref{eq:fp_trurb_coll_term}), (\ref{eq:long_Diml_Cdiff}), and (\ref{eq:Gk_dimle_ac_func}), which is a complicated task, since even in the case of homogeneous quasi - static plasma this system reduces to a nonlinear integral equation. Under this circumstances some additional simplifications are necessary. Taking into account the mentioned above condition of weak turbulence and assumption that only a small fraction of particles can be accelerated by it, and thus the turbulent fluctuations weakly affects the general dielectric qualities of plasma, below we neglect possible deviations of the VDF from the stationary one.    
\subsection{Particles ensemble with the Maxwellian VDF}
\label{subsec_Max_VDF}
\par The analytical investigation of the generalized velocity diffusion components, as it was mentioned in the previous section, is complicated by the presence of dispersion factor $\Lambda_{k}$ in the denominator of the Eq.~(\ref{eq:Gk_dimle_ac_func}), which requires the knowledge of the exact form of plasma particles VDF. However, in the limit of sufficiently small - scale wave fluctuations, i.e. $k\delta\ll1$, where $\delta = c/\omega_{p}$ is the skin length, or otherwise infinitely small plasma density, the influence of the screening effect can be neglected, and the $G_{k}^{(\infty)}$ function can be presented as follows: 
\begin{align}\label{eq:G_accel_func_sweep_integral}
   G_{k}^{(\infty)}(\xi,\beta)=\frac{\xi_{k}\beta^2}{\sqrt{\pi}}\int_{0}^{1} \frac{x^2\left(1-x^2\right)}{\left(1-\beta^2x^2\right)^2}\exp({-\xi^2_{k}\beta^2x^2})dx.
\end{align}
\par Though this formula apparently has a pole on the upper limit of the integral for the value $\beta = 1$, which results in the divergence of the acceleration function $G_{k}^{(\infty)}$, it should be noted that such situation is unphysical, since for all plasma particles $\beta<1$, and, besides that, we restrict out consideration only by nonrelativistic limit, i.e. $\beta\ll1$. Therefore for the defined range of parameters this function is free from singularities. 
\par In the absence of screening factor the integral in the Eq.~(\ref{eq:G_accel_func_sweep_integral}) can be liked to the first reduced hypergeometric function of two variables $\Phi_{1}$ \cite{batemanHigherTranscendentalFunctions1953}, and the above expression takes the form: 
\begin{align}\label{eq:G_accel_func_sweep_solution}
   G_{k}^{(\infty)}(\xi,\beta)=\frac{2\xi_{k}\beta^2}{15\sqrt{\pi}}\Phi_{1}\left(3/2,2;7/2;~\beta^{2},-\xi_{k}^{2}\beta^{2}\right).
\end{align}
\par In the limit of slow particles, i.e. $\beta\ll1$, the dependency on the first argument of the $\Phi_{1}$ value is expelled and the above formula is simplified to the expression containing a standard reduced hypergeometric function of one variable with the well-known analytical properties 
\begin{align}
    \label{eq:G_accel_func_sweep_approx}
   G_{k}^{(\infty)}(\xi,\beta)=\frac{2\xi_{k}\beta^2}{15\sqrt{\pi}}{}_{1}F_{1}\left(3/2;7/2;-\xi_{k}^2\beta^2\right).
\end{align}
\par The obtained formula (\ref{eq:G_accel_func_sweep_solution}) and the approximate expression (\ref{eq:G_accel_func_sweep_approx}) determines the nonmonotonic rate of particles acceleration for a fixed coherency parameter. For the case of very small particle velocity the acceleration efficiency function grows proportional to their energies, i.e. $\sim\beta^2$, and monotonically decreases in the range $\beta_{max}\ll\beta\ll1$, where $\beta_{max}$ is te value of particles velocity corresponding to the maximum of the function $G_{k}^{(\infty)}$.
\par
\begin{figure}[t]
	\centerline{
		\includegraphics[width=0.5\linewidth]{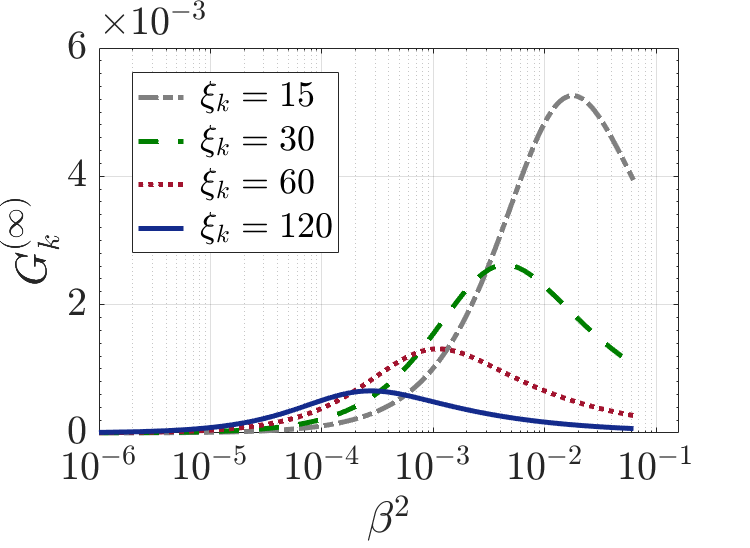}
		\includegraphics[width=0.5\linewidth]{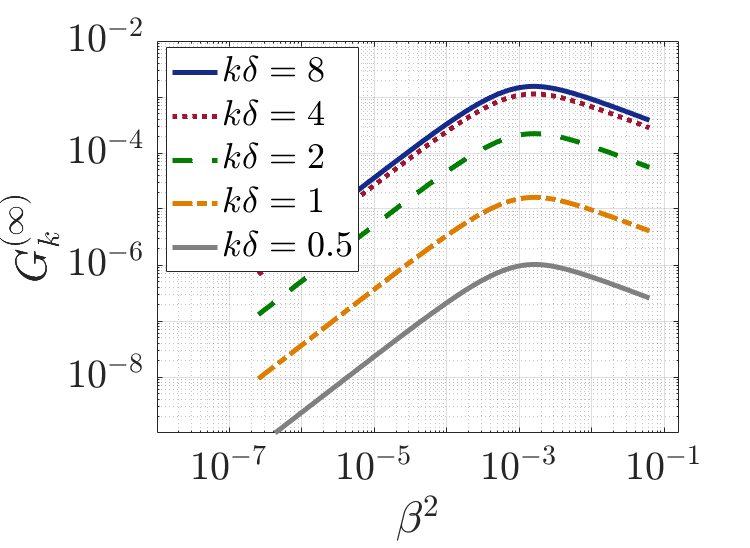}
	}
	\vspace*{-0.33\textwidth}
	\centerline{
		\Large \bf     
		\hspace{0.39 \textwidth}  \color{black}{(a)}
		\hspace{0.44 \textwidth}  \color{black}{(b)}
		\hfill
	}
	\vspace*{0.3\textwidth}
	\caption{(a) Dependency of the acceleration efficiency function on the absolute value of particles velocity for different values of turbulence coherency parameter $\xi_{k}$ and fixed wave number $k\delta = 8$. (b) The same as in the panel (a) for different values of wave numbers and fixed coherency parameter $\xi = 50$.}
	\label{fig:sweep-model}
\end{figure}

 The behavior of this quantity for a given turbulence wave vector is illustrated in Fig.~\ref{fig:sweep-model}(a). As it can be clearly seen, it has a prominent maximum, growing with the decrease of the coherency parameter $\xi_{k}$, corresponding to the particles energy value of most effective diffusion (and therefore acceleration) rate. The position of this maximum also depends on the value of the coherency parameter $\xi_{k}$, and with the decrease of it the maximum value of the $G_{k}^{(\infty)}$ function shifts to the larger values of particles energy. The approximate scaling law for this shift could be expressed as follows:
\begin{align}\label{eq:energy_scaling}
	\mathcal{E}\sim\tau_{coh}^{-2},
\end{align}
where $\mathcal{E}$ is the kinetic energy of plasma particles. 
\par However, the presence of sufficiently dense plasma modifies the dispersion $\Lambda_{k}$ factor in the denominator of the Eq.~(\ref{eq:G_accel_func_sweep_integral}) by the appearance of dielectric permittivity. In this case the turbulent quasi - magnetostatic fields generated by some external (to the considered charged particles ensemble) electric currents undergo the screening by the bulk plasma polarization currents, and anomalous skin effect have to be taken into account. 
\par For the further analysis of the energy diffusion of charged particles in a presence of quasi - magnetostatic turbulence the explicit form of the VDF and, consequently, $\Lambda_{k}$ function have to be specified. In the aim of simplicity and clarity of the qualitative dependencies we restrict our consideration by the Maxwellian VDF, though some other model distribution functions (namely, VDF with the power energy spectrum of particles, such as kappa - functions) are of significant interest (the possible production of the VDF deviation from the Maxwellian one during the process of particle acceleration is neglected for the reasons that was mentioned in the previous section). Under this assumptions the following formula for the dispersion $\Lambda_{k}$ factor, where an explicit expression for the transverse permittivity \cite{akhiezerPlasmaElectrodynamics11975} is applied, can be written in the form: 
\begin{align}
\label{eq:Lambda_dispersion_func}
    \Lambda_{k}(\beta x,k)= 1-\beta^2x^2
    \left\{1+ 
    i\sqrt{\frac{\pi}{2}}\frac{1}{k^2r_{D}^2}\frac{\beta_{T}}{\beta x}Z\left(\frac{\beta x}{\sqrt{2}\beta_{T}}\right)\right\}.
\end{align}
Here, $\beta_{T} = v_{T}/c$ denotes dimensionless thermal particle velocity, $r_{D}$ is Debye radius and $Z$ is the Faddeeva (or Kramp) function \cite{abramowitzHandbookMathematicalFunctions1972}.
\par After substitution of this expression into the Eq.~(\ref{eq:Gk_dimle_ac_func}) the explicit integral formula for the acceleration function $G_{k}^{(\infty)}$ can be obtained. The graph of this function for the case of fixed turbulence coherency parameter  $\xi_{k}$ and variable values of wave numbers $k$ is plotted in Fig.~\ref{fig:sweep-model}(b). In contrast to the Fig.~\ref{fig:sweep-model}(a) there is no maximum shift, however it should be noted, that the absolute value of this maximum in the range of small wave numbers, i.e. $k\lesssim 2/\delta$, scales approximately as the fourth power of it, which is the result of appearing screening effect from the dispersion term in the denominator of this formula. 
\par In the case, when the turbulent wave numbers are not necessary very large, and inequality $k\delta\gg1$ is not satisfied, the full dispersion factor have to be taken into account, and the integral expression for the acceleration efficiency function becomes more complicated. Therefore the analytical investigation of it dependency on the particles energy is not so straightforward. However, in the limit of sufficiently high particle velocities, i.e. $\beta_{T}\ll\beta\ll1$, the dispersion function (\ref{eq:Lambda_dispersion_func}) can be replaced by it approximate value and, basing on the results of the above discussion, the corresponding approximate formula can be obtain: 
\begin{align}
\label{eq:G_accel_func_sweep+screen_factor}
   G_{k}^{(\infty)}(\xi,\beta)\approx\frac{2\xi_{k}\beta^2}{15\sqrt{\pi}\left(1+1/k^2\delta^2\right)^2}\Phi_{1}\left(3/2,2;7/2;~\frac{\beta^2k^2\delta^2}{1+k^2\delta^2},-\xi_{k}^2\beta^2\right).
\end{align}
Form this expression the pointed out above scaling law of the $G_{k}^{(\infty)}$ function maximum value in the limit of large-scale turbulent fluctuations ($k\delta\ll1$) is clearly visible. This puts a rather strong limit on the range of wave numbers which can contribute to the acceleration mechanism based on interaction of charged particles with kinetic quasi - magnetostatic turbulence, such as generated by Weibel - type instabilities.   
\par  In the opposite limit of slow particles, i.e. $\beta\lesssim\beta_{T}$, there is no approximate analytical expression of Eq.~(\ref{eq:Gk_dimle_ac_func}) for both small and large - scale turbulent fluctuations. However for the short length perturbations the corresponding formula can be obtained as an approximation to Eq.~(\ref{eq:G_accel_func_sweep_solution}) in the slow particle limit, which practically coincides with the Eq.~(\ref{eq:G_accel_func_sweep_approx}).
\par On contrary, for the long wavelength range $k\delta\ll1$ the Eq.~(\ref{eq:G_accel_func_sweep_integral}) can be approximated by the formula:
\begin{align}
\label{eq:G_accel_finc_sweep_slow_particles}
   G_{k}^{(\infty)}(\xi,\beta)\approx\frac{k^4\delta^4}{\pi^{3/2}\xi_{k}}\frac{\beta_{T}^2}{\beta^2}\exp(-\xi^2_{k}\beta^2)\left[1+\left(1-\frac{1}{2\xi^2_{k}\beta^2}\right)\sqrt{\pi}\xi_{k}\beta\exp(\xi^2_{k}\beta^2)\operatorname{erf}\left(\xi_{k}\beta\right)\right],
\end{align}
where $\operatorname{erf}$ is the error function \cite{abramowitzHandbookMathematicalFunctions1972}. In this case the efficiency acceleration function is also proportional to the factor $k^{4}\delta^{4}$, and, therefore, due to the action of screening term the acceleration of particles of the whole energy range is preferable by the small - scale fluctuations. However, the dependency of the quantity $G_{k}^{(\infty)}$ on the plasma particle velocity in the Eq.~(\ref{eq:G_accel_finc_sweep_slow_particles}) is not straightforward and determined by the $\xi_{k}\beta$ value, which is the ratio of length of particles path during the coherency time $\tau_{coh}$ and the wave length of the field perturbation.     
\par It should be noted that the coherency time $\tau_{coh}$ can be some function of wave number $k$, as the turbulent fluctuations of different wave lengths may have different coherency times. Though, the determination of this function from the first principle is a hard task and requires a detailed knowledge of the statistical properties of the turbulent field, some model types of dependencies can be investigated.
\par Below, assuming the simplest form, however including some important particular cases \cite{shalchiPerpendicularTransportEnergetic2020}, we consider a power law for the coherency time as a wave number function:    
\begin{align}\label{eq:cor_factor}
		\xi_{k}:=kc\tau_{coh}(k)=\text{const}\times k^{\nu},
\end{align}
where $\nu$ is the unknown model power index.   
\par
\begin{figure}[t]   
	\centerline{\hspace*{0.015\textwidth}
		
		\includegraphics[width=0.32\linewidth]{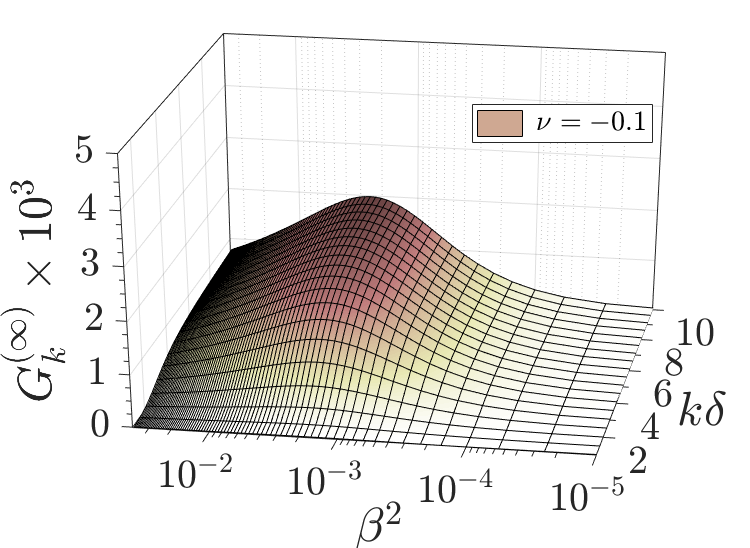}
		
		\includegraphics[width=0.32\linewidth]{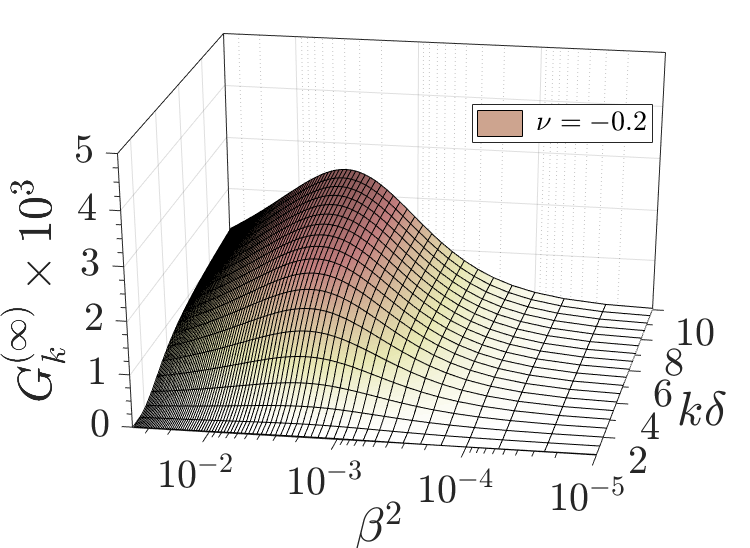}
		
		\includegraphics[width=0.32\linewidth]{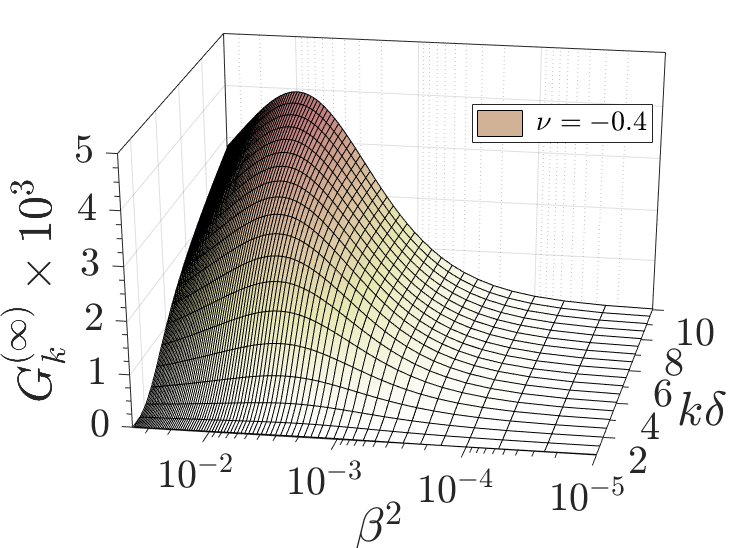}
	}
	\centerline{\hspace*{0.015\textwidth}
		\includegraphics[width=0.32\linewidth]{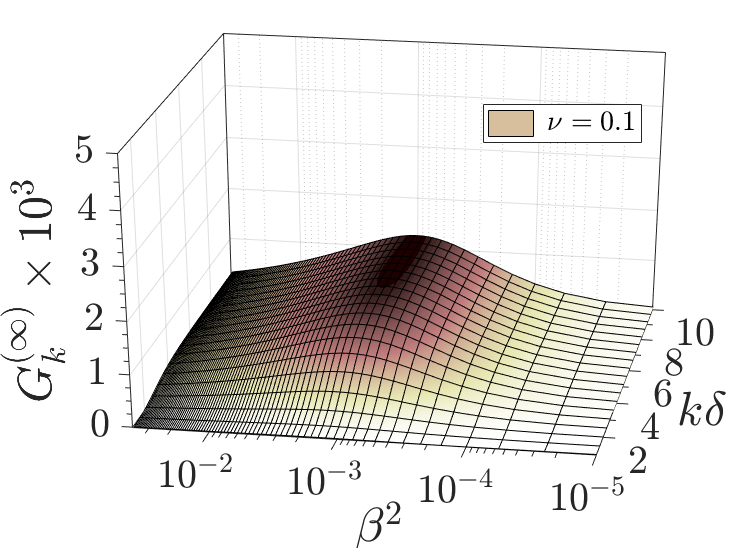}
		
		\includegraphics[width=0.32\linewidth]{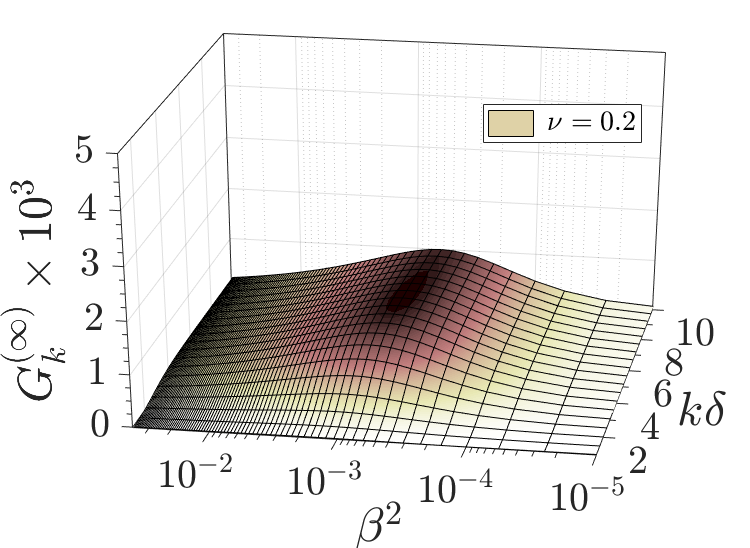}
		
		\includegraphics[width=0.32\linewidth]{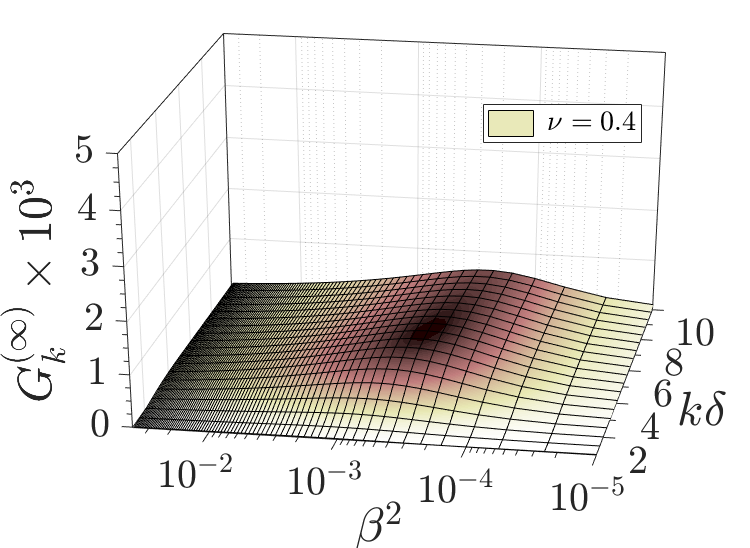}
	}
	\centerline{\hspace*{0.015\textwidth}
		\includegraphics[width=0.32\linewidth]{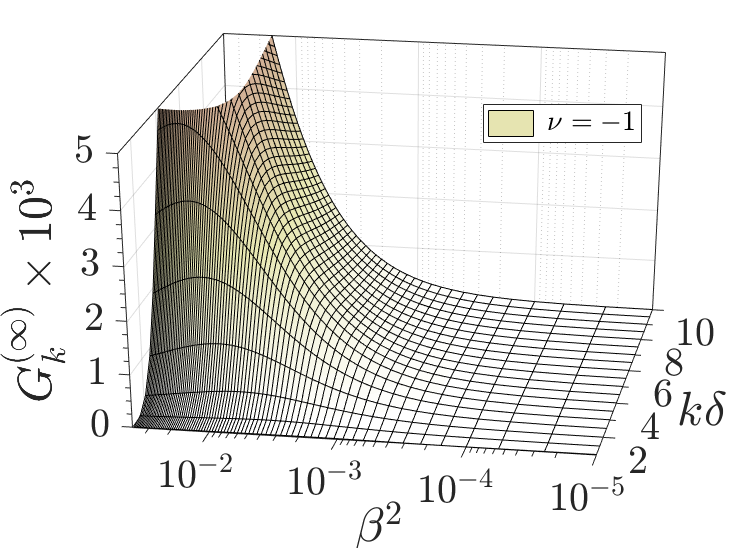}
		
		\includegraphics[width=0.32\linewidth]{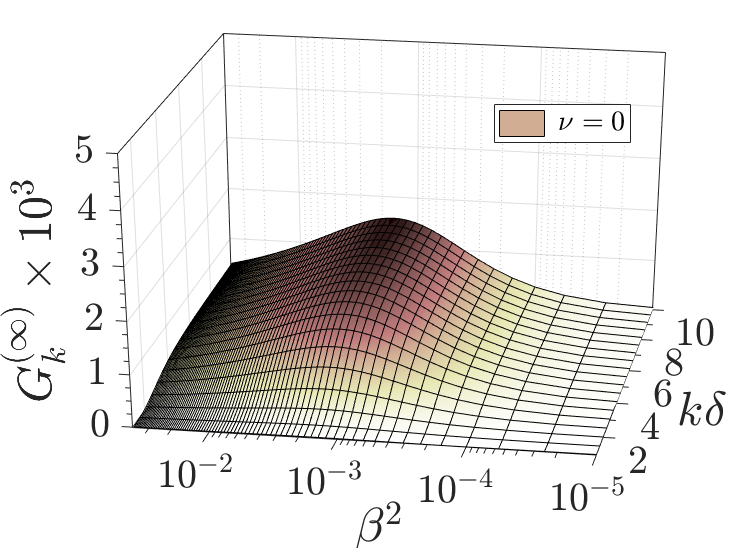}
		
		\includegraphics[width=0.32\linewidth]{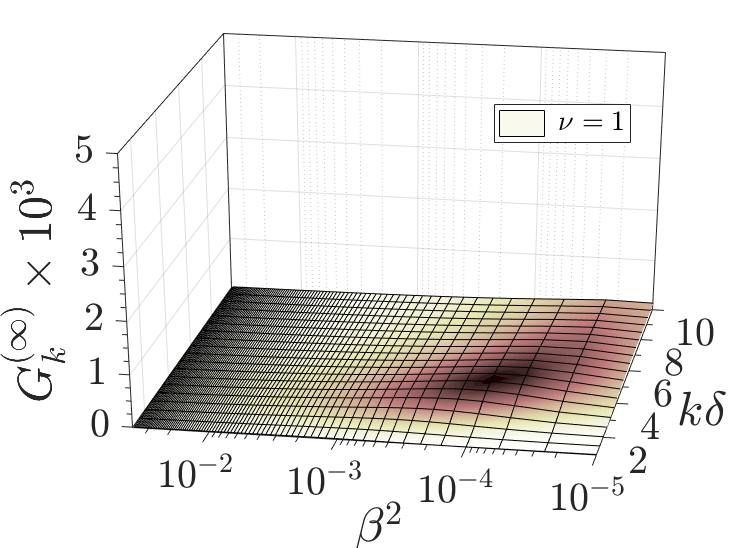}
	}
	\vspace*{-0.7\textwidth}
	\centerline{
		\Large \bf     
		\hspace{0.01 \textwidth}  \color{black}{(a)}
		\hspace{0.26 \textwidth}  \color{black}{(b)}
		\hspace{0.26 \textwidth}  \color{black}{(c)}
		\hfill
	}
	\vspace*{0.67\textwidth}
	\vspace*{-0.47\textwidth}
	\centerline{
		\Large \bf     
		\hspace{0.01 \textwidth}  \color{black}{(d)}
		\hspace{0.26 \textwidth}  \color{black}{(e)}
		\hspace{0.26 \textwidth}  \color{black}{(f)}
		\hfill
	}
	\vspace*{0.44\textwidth}
	\vspace*{-0.23\textwidth}
	\centerline{
		\Large \bf     
		\hspace{0.01 \textwidth}  \color{black}{(g)}
		\hspace{0.26 \textwidth}  \color{black}{(h)}
		\hspace{0.26 \textwidth}  \color{black}{(i)}
		\hfill
	}
	\vspace*{0.2\textwidth}
	\caption{The 2D plot of the acceleration efficiency function for the gaussian model form of dynamical correlation function with the wave number power law dependency of coherency time $\tau_{coh}\sim k^{\nu}$. The actual values of the power index $\nu$ are indicated in the legend}.
	\label{fig:accel_Gk}
\end{figure}

 The quantity $G_{k}^{(\infty)}$ as a function of particles velocities $\beta$ and turbulent coherency parameter $\xi_{k}$ is plotted in Fig.~\ref{fig:accel_Gk} for different values of the index $\nu$. From these graphics it is clear that the stochastic acceleration by kinetic quasi-magnetostatic turbulence is much more effective for the negative values of the power index $\nu$, i.e., when the coherency time $\tau_{coh}$ decreases with the increase of the module of a turbulent field wave vector, and the maximum value of the acceleration efficiency function grows in the small-scale turbulent fluctuations limit. Besides that it can be noted that in the case of wave number dependent coherency time the position of the value $\beta_{max}$ corresponding to the maximum of $G_{k}^{(\infty)}$ function also depends on a fixed value of $k$ and shifted to the range of large particles velocities for the negative power indexes for the short length  perturbations.  
\subsection{Generalized dynamical correlation function. Zeta model}
\label{subsec_zeta_m}
\par The results discussed in Secs.~\ref{subsec_gen_express} and \ref{subsec_Max_VDF} are based on the gaussian form of dynamical correlation function. However the real turbulence is not necessary characterized by this type of model functions and some generalization of the above consideration to a wider class of correlation functions is desirable. In the case of power law spectrum we adopt the following expression (elsewhere below is denoted as $\zeta$~-~model):
\begin{align}
\label{eq:dyn_corr_func_zeta}
    S_{k}^{(\zeta)}(\omega)=\frac{1}{\sqrt{\pi\zeta}}\frac{\Gamma(\zeta)}{\Gamma(\zeta-1/2)}\frac{\tau_{k}}{(1+\frac{1}{\zeta}\omega^{2}\tau_{k}^{2})^{\zeta}},
\end{align}
where $\zeta\geqslant1$. It can be easily seen that in the limit of infinite values of power index $\zeta$ this function reduces to the discussed above gaussian one. After substituting this formula in the Eq.~(\ref{eq:Gk_dimle_ac_func}) the corresponding expression for the quantity $G_{k}^{(\infty)}$ takes the form
\begin{align}
\label{eq:G_accel_fun_zeta_integral}
     G_{k}^{(\zeta)}(\xi,\beta)=\frac{\xi_{k}\beta^2}{\sqrt{\pi\zeta}}\frac{\Gamma(\zeta)}{\Gamma(\zeta-1/2)}\int_{0}^{1} \frac{x^2\left(1-x^2\right)dx}{|\Lambda_{k}(\beta x )|^2(1+\frac{1}{\zeta}\xi_{k}^{2}\beta^2x^2)^{\zeta}}.
\end{align}
\par As in the case of the gaussian model in the limit of small - scale turbulent fluctuations, $k\delta\ll1$, when the influence of the bulk plasma screening effect is neglected, this equation could be attributed to the Appell's hypergeometric function of two variables \cite{batemanHigherTranscendentalFunctions1953}: 
\begin{align}
\label{eq:G_accel_fun_zeta_solution}
   G_{k}^{(\zeta)}(\xi,\beta)=\frac{2\xi_{k}\beta^2}{15\sqrt{\pi\zeta}}\frac{\Gamma(\zeta)}{\Gamma(\zeta-1/2)}F_{1}\left(3/2,2,\zeta;7/2;~\beta^2,-\frac{\xi_{k}^2\beta^2}{\zeta}\right).
\end{align}
\par The same analysis of the acceleration efficiency function properties beyond the limit of short length turbulent field perturbation can be provided for $\zeta$ - model. As well as for gaussian model considered in previous section, in the limit of large particle velocity, i.e. $\beta_{T}\ll\beta\ll1$, the dispersion function (\ref{eq:Lambda_dispersion_func}) can be approximated in the same way as in Eq.~(\ref{eq:G_accel_func_sweep+screen_factor}) by simpler expression, which gives the $k\delta$ dependent scaling factor in the formula: 
\begin{align}
    \label{eq:G_accel_fun_zeta+screen}
   G_{k}^{(\zeta)}(\xi,\beta)\approx\frac{2\xi_{k}\beta^2}{15\sqrt{\pi\zeta}\left(1+1/k^2\delta^2\right)^2}\frac{\Gamma(\zeta)}{\Gamma(\zeta-1/2)}F_{1}\left(3/2,2,\zeta;7/2;~\frac{\beta^2k^2\delta^2}{1+k^2\delta^2},-\frac{\xi_{k}^2\beta^2}{\zeta}\right).
\end{align}
\par In the limit of slow particles ($\beta\lesssim\beta_{T}$) the analogous expression to the Eq.~(\ref{eq:G_accel_finc_sweep_slow_particles}) can be obtained in the following form:
\begin{align}\label{eq:Gk_zeta_slowlimit}
	G_{k}^{(\zeta)}(\xi,\beta)\approx\frac{4\xi_{k}\beta_{T}^{2}}{3\pi^{3/2}}\frac{k^{4}\delta^{4}\Gamma(\zeta)}{\sqrt{\zeta}\Gamma(\zeta-1/2)}{_2}F_{1}\left(1/2,\zeta;5/2;~-\frac{\xi_{k}^2\beta^2}{\zeta} \right). 
\end{align}
Here, ${_2}F_{1}$ denotes standard Gaussian hypergeometric function \cite{batemanHigherTranscendentalFunctions1953}.
\par
\begin{figure}[t]   
	\centerline{\hspace*{0.015\textwidth}
		
		\includegraphics[width=0.24\linewidth]{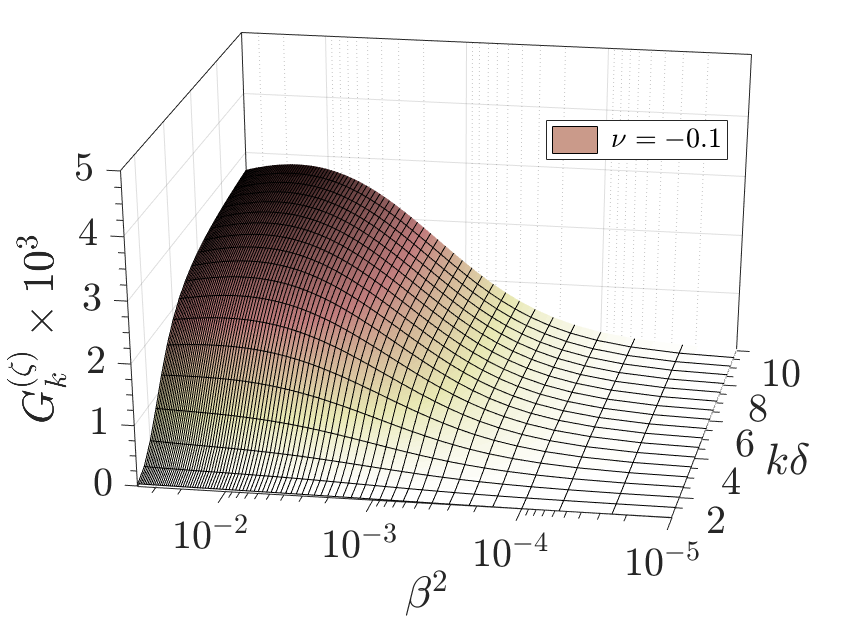}
		
		\includegraphics[width=0.24\linewidth]{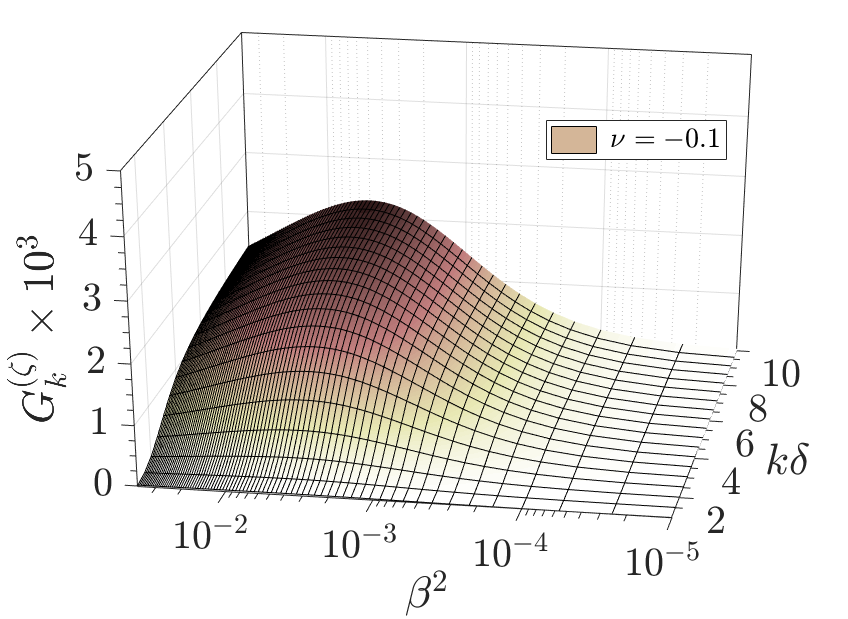}
		
		\includegraphics[width=0.24\linewidth]{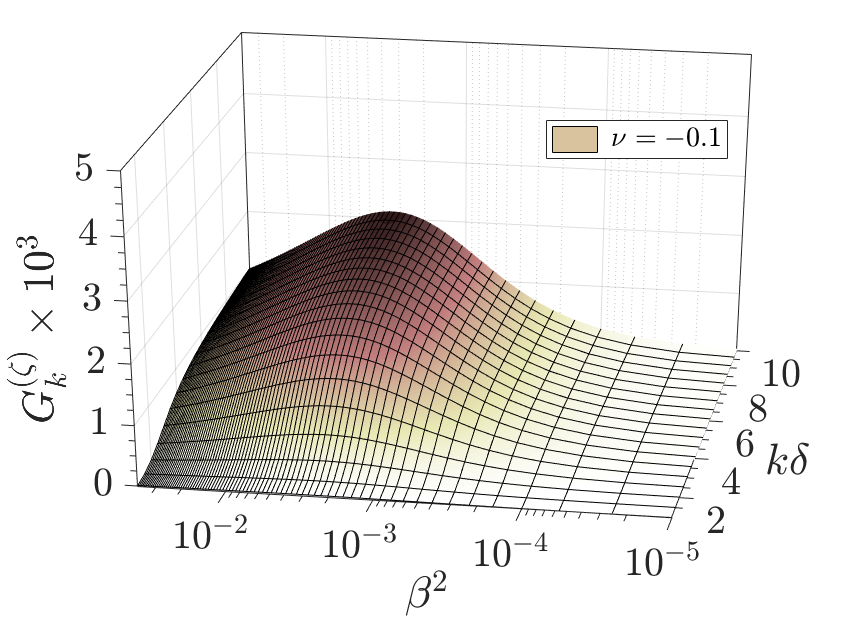}
		
		\includegraphics[width=0.24\linewidth]{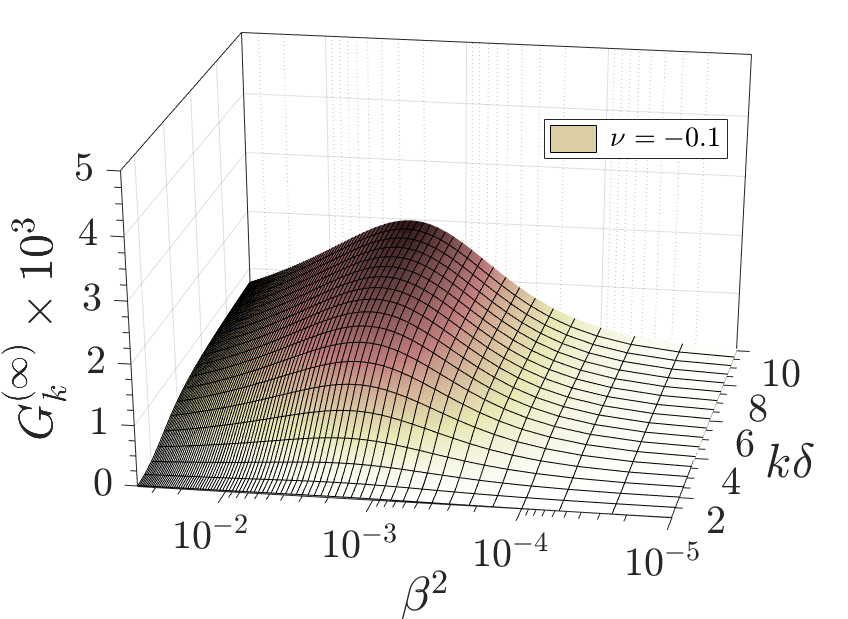}
	}
	\centerline{\hspace*{0.015\textwidth}

		\includegraphics[width=0.24\linewidth]{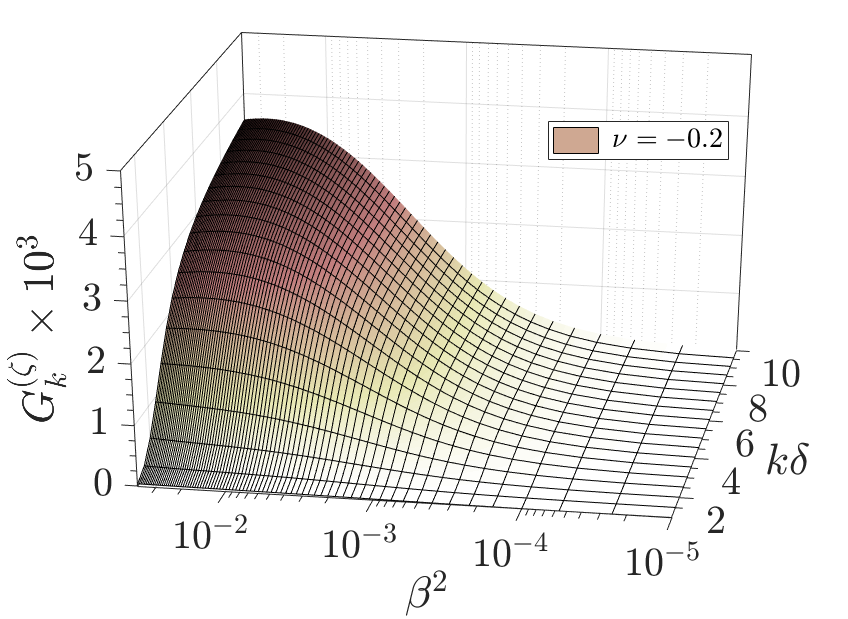}

		\includegraphics[width=0.24\linewidth]{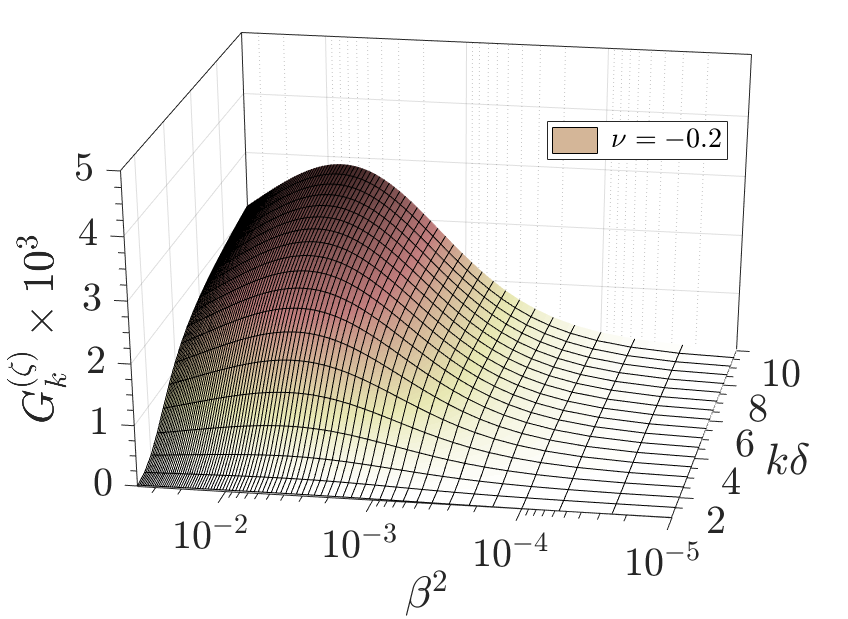}

		\includegraphics[width=0.24\linewidth]{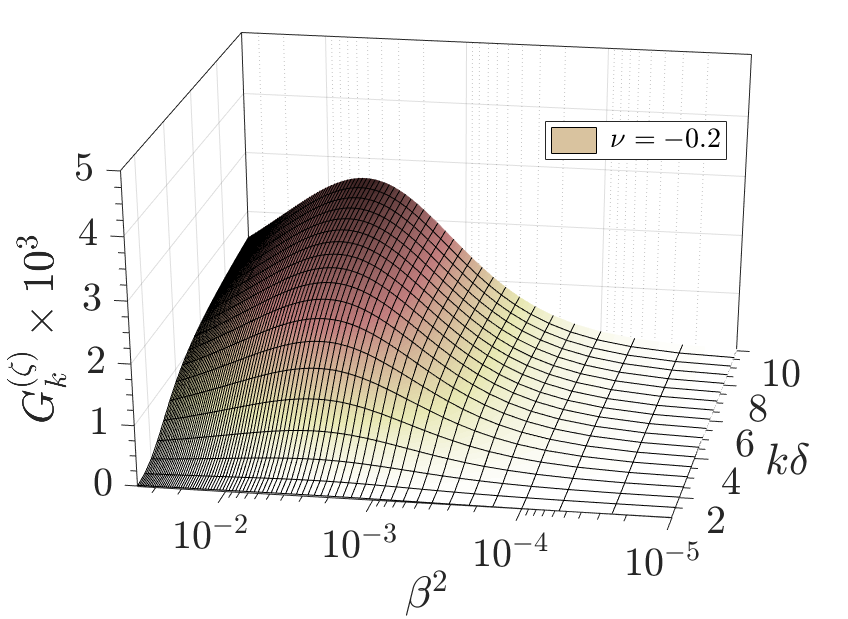}

		\includegraphics[width=0.24\linewidth]{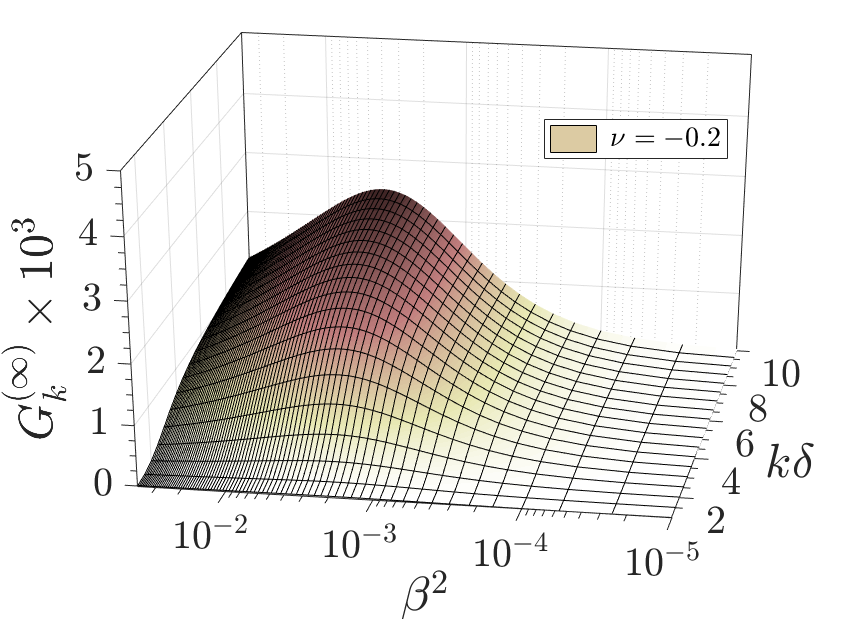}
	}
	\vspace*{-0.36\textwidth}
	\centerline{
		\Large \bf     
		\hspace{0.01 \textwidth}  \color{black}{(a)}
		\hspace{0.18 \textwidth}  \color{black}{(b)}
		\hspace{0.18 \textwidth}  \color{black}{(c)}
		\hspace{0.18 \textwidth}  \color{black}{(d)}
		\hfill
	}
	\vspace*{0.33\textwidth}
	\vspace*{-0.18\textwidth}
	\centerline{
		\Large \bf     
		\hspace{0.01 \textwidth}  \color{black}{(e)}
		\hspace{0.18 \textwidth}  \color{black}{(f)}
		\hspace{0.18 \textwidth}  \color{black}{(g)}
		\hspace{0.18 \textwidth}  \color{black}{(h)}
		\hfill
	}
	\vspace*{0.15\textwidth}
	\caption{The same as in the Fig.~\ref{fig:accel_Gk} for the $\zeta$ - model of dynamical correlation function [$\zeta = 1.5;~3;~6$ for (a) - (c) and (e) - (g), respectively,  and $\zeta = \infty$ for (d), (h)].}.
	\label{fig:zeta_sweep}
\end{figure}

 The dependency of the acceleration efficiency function $G_{k}^{(\zeta)}$ on the particles velocities and characteristic wave number for the $\zeta$ - model in comparison to the gaussian case ($\zeta=\infty$) is illustrated in Fig.~\ref{fig:zeta_sweep}. According to the presented figures the decrease of the $\zeta$ index lead to shift of the $G_{k}^{(\zeta)}$ function maximum to larger particles velocities even for the fixed coherency parameter value and forming a wider tails in the range of high energies, which is more preferable for the acceleration by quasi-static magnetic (or quasi - aperopdic electromagnetic) turbulence. Though the power law dependencies seems to be more relevant for the realistic turbulent processes, the investigation of the conditions under which such kind of turbulent fluctuations spectral distribution can be realized and their evolution during the self-consistent acceleration process is not the task for this work and does not considered here. 
\section{Quasi - stationary VDF and accelerated particle flux}
\label{sec4}
\par Basing on the obtained in the previous sections results for the particular analytical form of the acceleration efficiency function $G_{k}^{(\infty)}$, we are going to investigate the regime of weak acceleration of charged particles in nonrelativistic homogeneous plasma with kinetic quasi - magnetostatic turbulence. Taking into account both interparticle Coulomb and turbulent encounters the effective collision integral can be written as follows:
\begin{align}\label{eq:collision_term}
	\mathcal{C}\{f\}:= \frac{\partial f}{\partial t}\Big|_{C} + \frac{\partial f}{\partial t}\Big|_{Turb}.
\end{align}
As usual, the first term describes particle energy losses through their inner collisions and VDF thermalization. The second term as extensively discussed above is related to the the process of particle acceleration by interaction with a given nonpropagating (or weakly propagating) electromagnetic turbulent field fluctuations. 
\par Substituting a standard expression for the Coulomb term  \cite{gurevichAmountAcceleratedParticles1960,landauCourseTheoreticalPhysics101981} and turbulent collision integral (\ref{eq:long_Diml_Cdiff}) in the form of the generalized Fokker - Planck velocity diffusion operator into the Eq.~(\ref{eq:collision_term}), it can be easily obtained  
\begin{align}\label{eq:Stoss_general}
    \mathcal{C}\{f\}=\frac{1}{v^2}\frac{\partial}{\partial v}\left[\nu_{c}\left(\frac{T}{m}\right)^{3/2}f+ \left(v^2\mu_{\|}+\frac{\nu_{c}}{v}\left(\frac{T}{m}\right)^{5/2}\right)\frac{\partial f}{\partial v}\right].
\end{align}
The quantity $\nu_{c}$ appeared in this expression is the Coulomb collision frequency \cite{gurevichAmountAcceleratedParticles1960, landauCourseTheoreticalPhysics101981}.
 \par For the following analysis it is convenient to introduce a dimensionless longitudinal diffusion coefficient  $g(\beta):=(\mu_{\|}(\beta)/\nu_{c}\beta_{T}^{5}c^2)$. Hence, after some obvious manipulations the collision operator (\ref{eq:collision_term}) can be rewritten in the following form: 
\begin{align}\label{eq:St_dimless}
     \mathcal{C}\{f\}=\nu_{c}\beta_{T}^{3}\frac{1}{\beta^2}\frac{\partial}{\partial \beta}\left[f+\beta_{T}^{2} \left(\frac{1}{\beta}+\beta^2g(\beta)\right)\frac{\partial f}{\partial \beta}\right].
\end{align}
\par In the limit of weak acceleration, which is only considered in the present work, according to a standard theory \cite{gurevichAmountAcceleratedParticles1960} there exist a quasi - stationary solution for the VDF, which can be found from the equality of the collision term to zero, i.e. 
$\mathcal{C}\{f\} = 0$. Under this condition the Eq.~(\ref{eq:St_dimless}) reduces to the following one
\begin{align}\label{eq:quasistationary_equation}
   f+\beta_{T}^{2} \left(\frac{1}{\beta}+\beta^2g(\beta)\right)\frac{\partial f}{\partial \beta}= - S,
\end{align}
where $S$ is a constant flux of accelerated particles. Finally, the well - known algorithm for the solution of this equation  \cite{gurevichAmountAcceleratedParticles1960} gives:
\begin{align}\label{eq:VDF_solution_injection_region}
    f(\beta) = \sqrt{\frac{2}{\pi}}N\exp\left(-\frac{1}{\beta_{T}^2}\int_{0}^{\beta}\frac{\beta' d\beta'}{1+\beta'^{3}g(\beta')}\right) - S.
\end{align}
In the absence of external sources of particles, the normalization parameter $N$ appearing in this formula, however is not a constant, but a slow function of time, which is the result of appearing of the running away particles.
This formula in principal solves the task at hand, though the integral in the VDF can not be explicitly expressed as a function of particles energy and numerical computation is needed. 
\par However, motivating by the goal of getting simple analytical estimates, below we investigated some approximate solutions. In the limit of fast but nonrelativistic particles ($\beta_{T}\ll\beta\ll1$) for the gaussian model of dynamical correlation function, the dimensionless longitudinal diffusion coefficient (\ref{eq:long_Diml_Cdiff}) can approximated by the following formula:
\begin{align}\label{eq:long_coef_diff_sweep_dimless}
     g^{(\infty)}(\beta)\approx\frac{2\beta^2}{15\sqrt{\pi}\nu_{c}\beta_{T}^{5}}\left(\frac{4\pi q}{mc^2} \right)^2\int_{0}^{+\infty} \frac{W(k)\xi_{k}k^4\delta^4}{\left(1+k^2\delta^2\right)^2}\Phi_{1}\left(3/2,2;7/2;~\frac{\beta^2k^2\delta^2}{1+k^2\delta^2},-\xi_{k}^2\beta^2\right)\frac{dk}{2\pi kc}.
\end{align}
The same expression for the more general $\zeta$ - model takes the form:
 \begin{align}\label{eq:long_coef_diff_zeta_dimless}
     g^{(\zeta)}(\beta)\approx\frac{2\beta^2}{15\sqrt{\pi\zeta}\nu_{c}\beta_{T}^{5}}\left(\frac{4\pi q}{mc^2} \right)^2\frac{\Gamma(\zeta)}{\Gamma(\zeta-1/2)}\int_{0}^{+\infty} \frac{W(k)\xi_{k}k^4\delta^4}{\left(1+k^2\delta^2\right)^2}F_{1}\left(3/2,2,\zeta;7/2;~\frac{\beta^2k^2\delta^2}{1+k^2\delta^2},-\frac{\xi_{k}^2\beta^2}{\zeta}\right)\frac{dk}{2\pi kc}.
\end{align}
\par Substitution of the latter expression into the Eq.~ (\ref{eq:VDF_solution_injection_region}) gives the explicit formula for the quasi - stationary VDF. However the analytical behaviour of this function is not quite obvious and exact value of injection energy, i.e. particles energy at which acceleration prevails over the energy losses, is unknown. To simplify the above expressions we adopt some approximation assumptions. Taking into account that only nonrelativistic particles are under consideration  ($\beta\ll1$) the Eq.~(\ref{eq:long_coef_diff_zeta_dimless}) can be replaced by the more simple formula
\begin{align}\label{eq:long_coef_diff_sweep_dimless_slow_particles}
    g^{(\zeta)}(\beta)\approx\frac{2\beta^2}{15\sqrt{\pi\zeta}\nu_{c}\beta_{T}^{5}}\left(\frac{4\pi q}{mc^2} \right)^2\frac{\Gamma\left(\zeta\right)}{\Gamma\left(\zeta-1/2\right)}\int_{0}^{+\infty} \frac{W(k)\xi_{k}k^{4}\delta^{4}}{\left(1+k^{2}\delta^{2}\right)^2}{_{2}F_{1}}\left(3/2,\zeta;7/2;-\frac{\xi^2_{k}\beta^2}{\zeta}\right)\frac{dk}{2\pi kc}.
\end{align}
\par If the coherency time $\tau_{coh}$ decreases with the increase of turbulent fluctuation wave vector, i.e. negative power indexes $\nu<0$, then the most effective acceleration is provided by the small - scale fluctuations (large $k$). Then by the order of magnitude the acceleration function $G_{k}^{(\zeta)}$ can be estimated by its maximum value, and assuming the parameter $\xi_{k}\beta$ to be sufficiently small for all particles velocities under consideration (which is valid if the quantity $\tau_{0}k_{opt}c$, where $k_{opt}$ is the characteristic turbulent wave number, is not much larger then unit), one can obtain the following expression for the dimensionless longitudinal velocity diffusion coefficient:
\begin{align}\label{eq:long_coef_diff_sweep_dimless_fast_part_approx}
    g^{(\zeta)}(\beta)\approx\frac{2\beta^2}{15\sqrt{\pi\zeta}\nu_{c}\beta_{T}^{5}}\left(\frac{4\pi q}{mc^2} \right)^2\frac{\Gamma\left(\zeta\right)}{\Gamma\left(\zeta-1/2\right)}\int_{0}^{+\infty} W(k)\xi_{k}\left(\frac{k^{2}\delta^{2}}{1+k^{2}\delta^{2}}\right)^{2}\frac{dk}{2\pi kc}.
\end{align}
\par As it clearly seen from this equation, under the mentioned above approximations the dependency of the longitudinal diffusion coefficient on particles energies becomes much simpler, i.e. $g^{(\zeta)}(\beta)\sim\beta^2$. It is also worth noting that the last multiplier appeared in the integrand explicitly reflects the screening effect for the generalized diffusion coefficient in the long wave fluctuations limit. 
\par Introducing new parameter $y = \beta/\beta_{T}$, the Eq.~(\ref{eq:VDF_solution_injection_region}) takes the form:
\begin{align}\label{eq:VDF_solution_injection_region_norm}
    f(\beta) = \sqrt{\frac{2}{\pi}}N\exp\left(-\int_{0}^{\beta/\beta_{T}}\frac{y dy}{1 + \epsilon^{(\zeta)} y^{5}}\right) - S,
\end{align}
where the quntity $\epsilon^{(\zeta)}$ is the injection energy value \cite{gurevichAmountAcceleratedParticles1960}, which is determined by the expression   
\begin{align}\label{eq:injection_energy_dimless}
    \epsilon^{(\zeta)}\approx\frac{2\Gamma\left(\zeta\right)}{15\sqrt{\pi\zeta}\nu_{c}\Gamma\left(\zeta-1/2\right)}\left(\frac{4\pi q}{mc^2} \right)^2\int_{0}^{+\infty} W(k)\tau({k})\left(\frac{k^{2}\delta^{2}}{1+k^{2}\delta^{2}}\right)^{2}\frac{dk}{2\pi}.
\end{align}
From the Eq.~(\ref{eq:VDF_solution_injection_region_norm}) it is clerly seen that in vicinity of the injection energy the VDF becomes highly nonthermal and significantly differs from the Maxwellian distribution function. 
\par Though the integral in the last formula for the explicitly given fluctuations spectral distribution $W$ already can be integrated for a wide class of functions, for the sake of getting simple analytical estimations the last multiplier of the integrand in the Eq.~(\ref{eq:injection_energy_dimless}) can be replaced by the small wave number cutoff at the value $1/\delta$, thus we come to the expression:
\begin{align}\label{eq:injection_energy_dimless_approx}
    \epsilon^{(\zeta)}\approx\frac{2\Gamma\left(\zeta\right)}{15\sqrt{\pi\zeta}\nu_{c}\Gamma\left(\zeta-1/2\right)}\left(\frac{4\pi q}{mc^{2}} \right)^2\int_{1/\delta}^{+\infty} W(k)\tau({k})\frac{dk}{2\pi}.
\end{align}
\par Adopting a commonly used model for power law wave number distribution of turbulent fluctuating fields in the following form: \cite{shalchiPerpendicularTransportEnergetic2020}  
\begin{align}\label{eq:turbulence_spectr_distrib}
    W(k)\approx\frac{W_{0}}{\left(1+k^{2}l^{2}\right)^{p}}
\end{align}
and coherency time as a power law function $\tau(k)=\tau_{0}\left({k_{0}}/{k}\right)^{r}$, one can obtain the formula for the injection energy value
\begin{align}\label{eq:epsilon_zeta_integral}
    \epsilon^{(\zeta)}\approx\frac{\Gamma(\zeta)}{15\pi^{3/2}\sqrt{\zeta}\Gamma\left(\zeta-1/2\right)}\left(\frac{4\pi q}{mc^{2}} \right)^2\frac{W_{0}\tau_{0}}{\nu_{c}l}(k_{0}l)^{r}\int_{l/\delta}^{+\infty}\frac{dx}{x^{r}\left( 1+x^{2} \right)^{p}},
\end{align}
which also can be rewritten with use of the Gaussian hypergeometric function \cite{batemanHigherTranscendentalFunctions1953}
\begin{align}\label{eq:epsilon_zeta_solved}
    \epsilon^{(\zeta)}\approx\frac{\Gamma(\zeta)}{15\pi^{3/2}\sqrt{\zeta}\Gamma\left(\zeta-1/2\right)}\left(\frac{4\pi q}{mc^{2}} \right)^2\frac{W_{0}\tau_{0}}{\nu_{c}\delta} \frac{(k_{0}\delta)^{r}}{2p + r - 1}\left(\frac{\delta}{l}\right)^{2p}{_2}F_{1}\left(p,p + {r - 1}/{2};~p+{r + 1}/{2};~-\frac{\delta^2}{l^2}\right).
\end{align}
\par  In the limit of small enough scales of turbulence, i.e. $l\gg\delta$, the value of the  hypergeometric function in the expression above can be approximated by the unit, and thus a simple expression for the injection energy value can be obtained in the form:
\begin{align}\label{eq:epsilon_zeta}
    \epsilon^{(\zeta)}\approx\frac{\Gamma(\zeta)}{15\pi^{3/2}\sqrt{\zeta}\Gamma\left(\zeta-1/2\right)}\left(\frac{4\pi q}{mc^{2}} \right)^2\frac{W_{0}\tau_{0}}{\nu_{c}\delta} \frac{(k_{0}\delta)^{r}}{2p+r-1}\left(\frac{\delta}{l}\right)^{2p}.
\end{align}
\par For the case of weak acceleration process the injection energy is much larger then the bulk plasma thermal energy, and, therefore, for the running away particles the upper limit in the integral of the expression (\ref{eq:VDF_solution_injection_region}) can be replaced by infinite value. The corresponding integral takes the form:
\begin{align}\label{eq:Y_const}
    i_{5} = \int_{0}^{+\infty}\frac{\tilde x d\tilde x}{1+\tilde x^{5}}=\frac{\pi}{5\sin{\left(2\pi/5\right)}}\approx0.6607.
\end{align}
\par After the substitution of this quantity into the Eq.~(\ref{eq:VDF_solution_injection_region}), finally, the expression for the quasi - stationary VDF can be written approximated by the analytical expression:
\begin{align}\label{eq:quasistationary_VDF}
	f(\beta)\approx\sqrt{\frac{2}{\pi}}N(t)\exp\left(-\frac{i_{5}}{\epsilon^{2/5}}\right) \left\{\exp\left[\frac{B\left[1/(1+\epsilon\beta^5);~1-2/5,2/5\right]}{5\epsilon^{2/5}}\right]-1\right\}.
\end{align}
Here, the function $B$ is incomplete beta function \cite{abramowitzHandbookMathematicalFunctions1972}. Then, in this case
the corresponding formula for the flux of accelerated particles is approximately coincides with the following one
\begin{align}\label{eq:eq:flux_P_accel_part}
    \frac{dN}{dt}\approx - \sqrt{\frac{2}{\pi}}\nu_{c}N\exp\left(-\frac{i_{5}}{\epsilon^{2/5}}\right).
\end{align}
\par This results differs from the usual expressions, which can be obtained from the consideration of pure Fermi second order  acceleration mechanism \cite{gurevichAmountAcceleratedParticles1960, cytovicIntroductionTheoryPlasma1972}, i.e. acceleration by collisions with random moving magnetic clouds, by the power index of the injection energy scaling law in the equation above, which is $2/5$ instead of $1/2$ as in the work \cite{gurevichAmountAcceleratedParticles1960}. However, the obtained results are based on a range of quite rude approximations and have to be considered as an qualitative estimation by the order of magnitude, which is the goal of this work. More precise calculations could be done by the numerical methods and are of significant interest. Nevertheless, the applicability of the results discussed above to real quasi - magnetostatic plasma turbulence is largely limited by the model assumptions about dynamical correlation function, which require approvements by more experimental or numerical data.

\section{Conclusions}
\label{sec5}
\par The stochastic particles acceleration by weak kinetic turbulence, produced by electromagnetic aperiodic (or quasi - aperiodic) instabilities, such as Weibel - type ones, in a homogeneous nonrelativistic unmagnetized plasma is considered in the framework of quasi - linear kinetic approach. For the model type of spectral distributions of electric current densities fluctuations the analytical properties of the generalized velocity longitudinal diffusion coefficient as a function of particles energies and characteristic time of turbulent field coherency are investigated.
The analytical approximate expressions for the flux of accelerated particles, injection energy and quasi - stationary velocity distribution function are obtained.
\par Although the results of this work mainly rely on some model assumptions about spectral distributions of turbulent quasi-static magnetic fields, which are needed to be confirmed by numerical simulations, such as by particles in cells codes \cite{borodachevDynamicsSelfConsistentMagnetic2017}, or experimental data, the basic idea of this work is to highlight some novel aspects of the well-known mechanism of stochastic acceleration for particles in magnetic turbulence, which is quite robust and can be realized in wide range of cosmic and laboratory plasma conditions.
\par However some problematic questions for this research have to be pointed out. Besides the above mentioned limitations, one of the important aspect of the considered acceleration process, which is out of the scope of the above discussion, is the backward impact of the accelerated particles on the turbulent fields. In this work the intensity of the turbulent fluctuations is considered to be fixed, which is not a self-consistent approach, and the kinetic equation for the accelerated particles has to be completed by the corresponding equation for the spectral distribution of quasi - magnetostatic field. The effects of anisotropic turbulence, neglected in this work, are of significant interest. Besides that, no energy loss process for the run away particles, which limit acceleration mechanism for sufficiently high energies, was taking into account, and, therefore, the particular energy distribution of the accelerated particles is not considered. The generalization of the task at hand to a case of relativistic and magnetoactive plasmas is of great importance. A special attention deserves the problem of description of the plasma particles acceleration by kinetic quasi - magnetostatic fields beyond the weak turbulence approximation.    
\par All of the noted above problems requires a detailed consideration and have to be a task for a separate work.
\\ 

\textbf{Acknowledgements.} This work is supported by a of Russian Science Foundation grant No. 22-12-00308-P.

\bibliography{biblio}

\end{document}